\documentclass[%
 reprint,
 amsmath,amssymb,
 aps,
 prl,
 superscriptaddress
]{revtex4-2}
\usepackage{graphicx}
\usepackage{dcolumn}
\usepackage{bm}
\usepackage{lipsum}
\usepackage{braket}
\usepackage{siunitx}
\usepackage{epigraph}
\usepackage{todonotes}
\setcitestyle{super} 
\usepackage{hyperref}

\begin{document}

\title{Andreev Spectroscopy via Higher Levels of a Superconducting Gatemon Qubit}

\author{David Feldstein-Bofill}
\email{david.bofill@nbi.ku.dk}
\affiliation{NNF Quantum Computing Programme, Niels Bohr Institute, University of Copenhagen, Denmark}

\author{Zhenhai Sun}
\affiliation{NNF Quantum Computing Programme, Niels Bohr Institute, University of Copenhagen, Denmark}

\author{Ksenia Shagalov}
\affiliation{NNF Quantum Computing Programme, Niels Bohr Institute, University of Copenhagen, Denmark}

\author{Shikhar Singh}
\affiliation{NNF Quantum Computing Programme, Niels Bohr Institute, University of Copenhagen, Denmark}

\author{Jacob Hastrup}
\affiliation{NNF Quantum Computing Programme, Niels Bohr Institute, University of Copenhagen, Denmark}

\author{Landry Bretheau}
\affiliation{Laboratoire de Physique de la Mati\`ere condens\'ee, CNRS, École polytechnique, Institut Polytechnique de Paris, 91120 Palaiseau, France}

\author{Valla Fatemi}
\affiliation{School of Applied and Engineering Physics, Cornell University, Ithaca, NY, 14853, USA}

\author{Svend Krøjer}
\affiliation{NNF Quantum Computing Programme, Niels Bohr Institute, University of Copenhagen, Denmark}

\author{Morten Kjaergaard}
\email{mkjaergaard@nbi.ku.dk}
\affiliation{NNF Quantum Computing Programme, Niels Bohr Institute, University of Copenhagen, Denmark}

\date{\today}

\begin{abstract}
The energy spectrum of a superconducting qubit carries information about the transmission channels of its Josephson junction. However, the lowest transitions provide limited information about the underlying channel distribution. Here, we use multilevel spectroscopy of a qubit with a gate-tunable semiconductor weak link to reconstruct individual channel transmissions. Transitions up to the fifth excited state reveal smoothly evolving channel trajectories and predominantly sequential channel opening under electrostatic gating. We further derive analytical relations between the qubit spectrum and the first three transmission power sums, allowing us to infer the microscopic channel structure without fitting individual transmissions. Finally, we include finite-length corrections, which do not change the qualitative channel evolution but modify the inferred transmission values.
\end{abstract}

\maketitle

\section{Introduction}

Josephson junctions connect microscopic superconducting transport to the dynamics of macroscopic quantum circuits~\cite{krantz2019quantum,kim2026advances}. In superconducting qubits, the junction's energy--phase relation determines the anharmonic spectrum, providing a link between the microscopic properties of the junction and its measurable energy levels~\cite{koch2007charge,kringhoj2018anharmonicity}. While the lowest transitions characterize the qubit frequency and anharmonicity, higher excited states are increasingly sensitive to higher harmonics of the Josephson potential, revealing finer details of its energy--phase relation~\cite{shagalov2026higher}.

Multilevel spectroscopy has recently revealed higher Josephson harmonics in conventional Al/AlO$_x$/Al tunnel junctions, attributed to a combination of intrinsic high-transparency channels~\cite{willsch2024observation} and extrinsic series inductance in the superconducting leads~\cite{kim2025emergent}. In gatemons, superconducting qubits incorporating gate-tunable semiconductor weak links~\cite{larsen2015semiconductor, de2015realization,feldstein2025gatemon,wang2019coherent,riechert2025carbon,pita2027novel}, the Josephson potential is governed by Andreev bound states whose energies depend on the transmission probabilities $\{\tau_i\}$ of the conduction channels. Electrostatic tuning of these transmissions therefore modifies both the qubit frequency and its higher-level spectrum~\cite{kringhoj2018anharmonicity}.

Previous experiments have investigated superconducting weak links through multiple Andreev reflections~\cite{scheer1997conduction,goffman2017conduction}, current--phase-relation measurements~\cite{della2007measurement,spanton2017current,hart2019current}, and microwave spectroscopy of Andreev states~\cite{bretheau2013supercurrent,bretheau2013exciting,van2017microwave,hays2018direct,fatemi2022microwave, bargerbos2023spectroscopy,wesdorp2024microwave,hinderling2024direct,elfeky2025microwave}. Flux-dependent spectroscopy of superconducting qubit circuits has also been used to characterize channel transmissions~\cite{larsen2020parity,liu2025strongly,feldstein2026controlled}. 
Gatemon spectroscopy has further established that anharmonicity contains information about the number and transmission of conduction channels~\cite{kringhoj2018anharmonicity,zheng2024coherent,hertel2022gate}.

Here, we use multilevel spectroscopy of a single gatemon, resolving transitions up to the fifth excited state, to reconstruct the gate-dependent trajectories of individual transmission channels without requiring a SQUID loop or external phase biasing. The reconstruction reveals two distinct, smoothly evolving channels at low frequencies and up to six transmitting channels at higher frequencies, with predominantly sequential channel opening in both regimes. We further derive perturbative relations connecting the three lowest qubit transitions to the first three transmission power sums, providing a complementary characterization of the channel distribution without fitting individual transmissions. Finally, we examine how finite-length corrections to the Josephson energy--phase relation affect the inferred channel structure.

\begin{figure}[t!]
\centering
\includegraphics{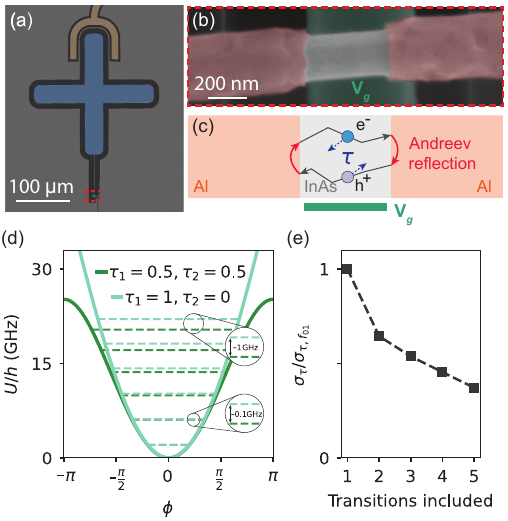}
\caption{(a) False-colored scanning electron micrograph of the gatemon device. (b) False-colored SEM image of the InAs/Al nanowire junction, defined by etching a $\sim\SI{270}{nm}$ segment of the epitaxial Al shell. A local electrostatic gate (green) is patterned underneath the junction. (c) Schematic of Andreev bound states in a short S--Sm--S junction. Andreev reflection at the superconducting contacts and normal scattering in the weak link determine the channel transmission probability $\tau$, which is tuned by $V_g$.
(d) Gatemon potential for two channel configurations with the same harmonic Josephson energy but different transmission distribution. Dashed lines indicate quantized energy levels. (e) Relative uncertainty of the extracted transmission, $\sigma_\tau/\sigma_{\tau,f_{01}}$, obtained from a simulated gatemon spectrum with $\tau=1$. The uncertainty is normalized to the value obtained using only $f_{01}$ and decreases as higher transitions are included in the fit.
\label{fig:anh_f1}}
\end{figure}

Figure~\ref{fig:anh_f1} introduces the device and the principle used throughout this work. The gatemons investigated here were previously characterized in Ref.~\cite{feldstein2025gatemon}. The Josephson junction consists of an InAs nanowire with an epitaxial Al shell, interrupted to form a short semiconductor weak link and controlled by a local electrostatic gate (Figs.~\ref{fig:anh_f1}(a),(b)). This S--Sm--S junction replaces the oxide tunnel barrier of a conventional transmon by a mesoscopic conductor whose Josephson energy is carried by Andreev bound states. In the short-junction limit, the Andreev bound-state energies are determined by the transmission eigenvalues of the weak link~\cite{beenakker1991universal}, and the circuit is described by

\begin{equation}
    \hat H = 4E_C(\hat n-n_g)^2 + U_{\mathrm{S-Sm-S}}(\hat\phi),
    \label{eq:gatemon_hamiltonian}
\end{equation}
with
\begin{equation}
    U_{\mathrm{S-Sm-S}}(\hat \phi)
    =
    -\Delta \sum_i
    \sqrt{1-\tau_i\sin^2(\hat \phi/2)} .
    \label{eq:ssms_potential}
\end{equation}
Here $E_C=e^2/2C$ is the charging energy, $\Delta$ is the induced superconducting gap, and $\tau_i$ are the transmission probabilities of the conduction channels.

The lowest gatemon transition is primarily determined by the curvature of the potential near its minimum~\cite{kringhoj2018anharmonicity}, whereas higher transitions are increasingly sensitive to its non-parabolic structure and therefore to how the total transmission is distributed among channels. This is illustrated in Fig.~\ref{fig:anh_f1}(d): two junctions with the same harmonic Josephson energy but different channel composition have similar low-energy curvature, while their higher levels separate. Measuring several transitions therefore gives access not only to the effective Josephson energy, but also to information about the underlying transmission distribution.

Our first approach is to extract the channel transmissions $\{\tau_i\}$ by fitting the measured transition frequencies to the eigenvalues of the gatemon Hamiltonian in Eqs.~\eqref{eq:gatemon_hamiltonian} and~\eqref{eq:ssms_potential}. Including higher transitions provides additional constraints on the channel transmissions by probing the non-parabolic structure of the Josephson potential. To illustrate this principle, Fig.~\ref{fig:anh_f1}(e) shows a simulated gatemon spectrum with a single channel of known transmission, $\tau=1$. We simulate noisy transition frequencies and refit the Hamiltonian while progressively including higher transitions. The relative uncertainty of the extracted transmission, $\sigma_\tau/\sigma_{\tau,f_{01}}$, where $\sigma_{\tau,f_{01}}$ is the uncertainty obtained using only the lowest transition $f_{01}$, decreases as additional transitions are included, illustrating the information gained from higher excited-state spectroscopy.

\section{Channel reconstruction}

\begin{figure}[t!]
\centering
\includegraphics{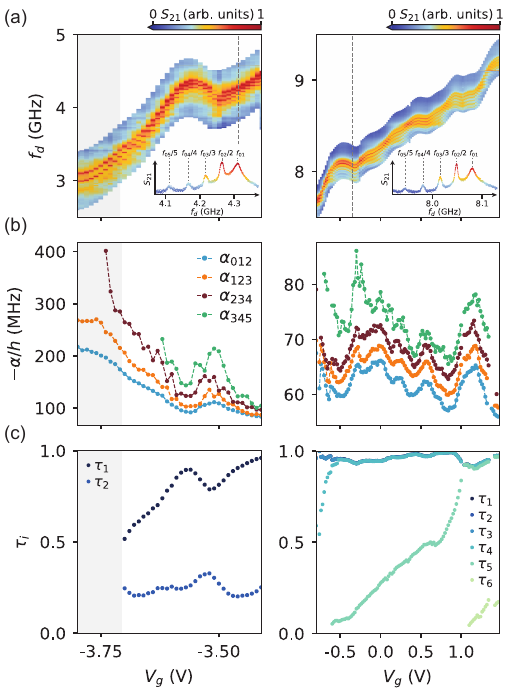}
\caption{(a) Two-tone spectroscopy versus gate voltage in the low- (left) and high-frequency (right) regimes, with color indicating the readout-resonator transmission magnitude. Insets show representative multi-transition spectra, from which transitions up to $f_{05}/5$ are extracted. (b) Extracted anharmonicities $\alpha_{012}$, $\alpha_{123}$, $\alpha_{234}$, and $\alpha_{345}$. In the low-frequency regime, the anharmonicities decrease strongly in magnitude with increasing $V_g$ and progressively converge, consistent with increasing channel transmission. In the high-frequency regime, they remain substantially reduced and clustered near the high-transmission limit. (c) Channel transmissions extracted from the short-junction model in the low-frequency (left) and high-frequency (right) regimes, revealing two distinct, smoothly evolving channels at low frequencies and a predominantly sequential opening of up to six channels at higher frequencies. Several highly transmitting channels overlap near unit transmission, making them difficult to distinguish visually. The gray shaded region indicates gate voltages excluded from the channel reconstruction because too few higher transitions could be reliably resolved.
\label{fig:anh_f2}}
\end{figure}

We first use the measured multi-transition spectrum to reconstruct the transmission channels of the weak link. Figure~\ref{fig:anh_f2}(a) shows the two-tone spectroscopy performed over a wide range of drive powers in two gate-voltage regimes, separated by a region where the qubit approaches the readout resonator. The observed resonances correspond to $k$-photon transitions at drive frequencies $f_{0k}/k$, with $k$ up to 5. Since different transitions are visible at different excitation powers, we average the measured response over suitable power windows for each transition. Each transition peak is then fitted with a Lorentzian to extract its center frequency (see Supplemental Material~\cite{SM}).  The resulting set of transitions provides multiple constraints on the Josephson potential at each gate voltage.

The anharmonicities, defined as $\alpha_{ijk}=h(f_{jk}-f_{ij})$, are shown in Fig.~\ref{fig:anh_f2}(b). As the gate voltage increases, the qubit frequency $f_{01}$ evolves nonmonotonically, while the measured anharmonicities evolve from the low- to high-transmission limit, consistent with the opening of Andreev channels~\cite{kringhoj2018anharmonicity}.

To reconstruct the microscopic channel transmissions underlying this evolution, we fit the measured multiphoton transition frequencies $f_{0n}/n$ to the eigenvalues $(E_n-E_0)/nh$ of the gatemon Hamiltonian [Eqs.~\eqref{eq:gatemon_hamiltonian} and ~\eqref{eq:ssms_potential}]. The channel transmissions ${\tau_i}$ are treated as gate-dependent parameters, while $E_C$ and $\Delta$ are shared across the dataset. The gatemon spectrum provides up to five independent transition frequencies per gate voltage, constraining the Josephson potential beyond its leading harmonic contribution.

We first consider the low-frequency regime, where two dominant channels are sufficient to reproduce the measured spectrum. Here, 141 transition frequencies measured at 30 gate voltages constrain 62 parameters: two transmissions per gate voltage and the two global circuit parameters. 
Several combinations of $E_C$ and $\Delta$, varying by approximately $\pm5\%$, yield comparably small residuals, reflecting their partial correlation. We select $E_C/h=\SI{200}{MHz}$ and $\Delta/h=\SI{43}{GHz}$, which minimize the mean fit RMSE. As detailed in the Supplemental Material~\cite{SM}, these variations yield qualitatively similar channel trajectories. Thus, while the precise numerical values of the extracted transmissions depend weakly on the chosen global parameters, the inferred channel structure and its gate evolution are robust.

The reconstructed transmissions are shown in Fig.~\ref{fig:anh_f2}(c), left. The two channels form distinct, smoothly evolving trajectories despite being fitted independently at each gate voltage, without explicit continuity constraints. The reconstruction reveals a strongly nonuniform opening of the weak link: one channel rapidly approaches unit transmission, while the second remains less transparent and evolves more gradually. 

At higher qubit frequencies, additional channels are required to reproduce the measured spectrum. Keeping the global circuit parameters fixed, we fit 542 transition frequencies across 110 gate voltages, selecting the minimum number of channels that satisfies the fit-quality criterion (see Supplemental Material~\cite{SM}). Four or five channels are sufficient at 93 gate voltages, while six-channel configurations are selected at the remaining 17 points. The reconstructed transmissions, shown in Fig.~\ref{fig:anh_f2}(c), right, reveal a predominantly sequential opening of the weak link: four channels are already appreciably transmitting at the beginning of this regime, followed by the increase of a fifth channel toward high transmission and the subsequent opening of a sixth. Several highly transmitting channels overlap near unit transmission, making them difficult to distinguish visually.

\section{Channel structure}

The full-spectrum reconstruction in Fig.~\ref{fig:anh_f2}(c) provides a channel-resolved description of the weak link. 
We now ask what information about the transmission distribution can be extracted from the three lowest transitions, without fitting the individual channels.

To relate the measured gatemon spectrum to the transmission distribution, we expand the Josephson potential around its minimum, $\phi=0$, up to sixth order \cite{kringhoj2018anharmonicity}:

\begin{equation}
    \label{eqn:anh2}
    U_\text{S-Sm-S}(\phi)\simeq
    \frac{E_J}{2}\phi^2
    -\frac{E_JF_1}{24}\phi^4
    +\frac{E_JF_2}{720}\phi^6,
\end{equation}

where constant terms have been omitted. Defining the
transmission power sums as $S_p=\sum_i\tau_i^p$,
the coefficients are given by

\begin{equation}
    E_J=\frac{\Delta}{4}S_1,
\end{equation}
\begin{equation}
    F_1=1-\frac{3S_2}{4S_1},
\end{equation}
\begin{equation}
    F_2=1-\frac{15S_2}{4S_1}
    +\frac{45S_3}{16S_1}.
\end{equation}

The dimensionless factors $F_1$ and $F_2$ characterize deviations of the Josephson potential from a sinusoidal form. For $f_{01}>\SI{3.8}{GHz}$, we estimate $E_J/E_C\gtrsim50$, corresponding to an expansion parameter $\lambda=\sqrt{E_C/8E_J}\lesssim0.05$. 
The accuracy of the perturbative approximation, particularly for higher excited states, is examined in the Supplemental Material~\cite{SM}.
The resulting expressions for the first three transmission
power sums in terms of the qubit frequency and anharmonicities are
\begin{equation}
    S_1\simeq
    \frac{(hf_{01}-\alpha_{012})^2}
    {2\Delta E_C},
\label{eq:S1}
\end{equation}
\begin{equation}
    S_2\simeq
    \frac{4}{3}S_1
    \left(1+\frac{\alpha_{012}}{E_C}\right),
\label{eq:S2}
\end{equation}

\begin{equation}
\begin{aligned}
S_3&\simeq
\frac{64}{45}S_1
\Bigg[
1+\frac{5}{4}\frac{\alpha_{012}}{E_C}
\\
&\quad
+\frac{3}{16}
\frac{\alpha_{123}-\alpha_{012}}{E_C}
\frac{hf_{01}-\alpha_{012}}{E_C}
\\
&\quad
+\frac{17}{32}
\left(\frac{\alpha_{012}}{E_C}\right)^2
\Bigg].
\end{aligned}
\label{eq:S3}
\end{equation}

Building on the established connection between gatemon anharmonicity and channel transmission~\cite{kringhoj2018anharmonicity}, our analysis provides access to the first three transmission power sums. While $S_1$ determines the total transmission, $S_2$ and $S_3$ progressively emphasize highly transmitting channels. These higher-order power sums therefore distinguish different channel distributions with the same total transmission, without requiring an explicit channel reconstruction.

\begin{figure}[t!]
\centering
\includegraphics{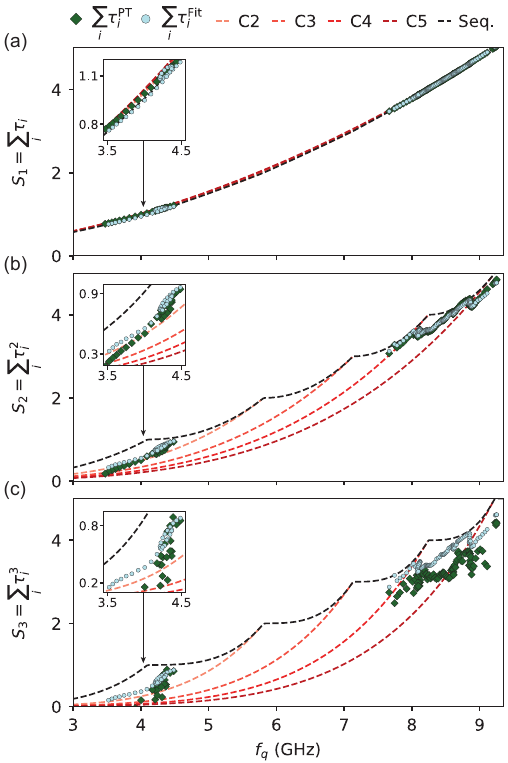}
\caption{First three power sums of the channel transmissions: (a) $\sum_i\tau_i$, (b) $\sum_i\tau_i^2$, and (c) $\sum_i\tau_i^3$, as a function of qubit frequency.
Green diamonds show the values obtained from the three lowest measured transitions using the perturbative expressions, while blue circles are calculated from the channel transmissions extracted from the full-spectrum fit with the short-junction model.
Dashed red curves show collective-opening models with $2$--$5$ equally transmitting channels (C2--C5), while the black dashed curve shows a sequential-opening model in which each channel approaches unit transmission before the next opens.
Insets highlight the low-frequency regime.\label{fig:anh_f3}}
\end{figure}

Using the measured transition frequencies and the global parameters $E_C$ and $\Delta$, we evaluate the transmission power sums from Eqs.~\eqref{eq:S1}--\eqref{eq:S3}. Figure~\ref{fig:anh_f3}(a)-(c) compares these values with those calculated from the full-spectrum channel reconstruction. The two approaches agree closely for $S_1$ and reproduce the same overall evolution of $S_2$. Larger discrepancies arise for $S_3$, particularly at low qubit frequencies, where the perturbative approximation becomes less accurate (see Supplemental Material~\cite{SM}).

To interpret the channel structure, we compare the transmission power sums with two limiting scenarios: collective opening, where all channels have equal transmission, and sequential opening, where each channel reaches unit transmission before the next opens. In the low-frequency regime, $S_2$ lies between these limits for two channels, consistent with the unequal channel transmissions reconstructed in Fig.~\ref{fig:anh_f2}(c). At higher frequencies, $S_2$ approaches the sequential-opening trajectory, indicating a strongly nonuniform transmission distribution dominated by highly transmitting channels. Although $S_3$ exhibits larger deviations, its overall evolution is consistent with this picture and with the full-spectrum reconstruction in the right panel of Fig.~\ref{fig:anh_f2}(c).

Applying the same transmission power-sum analysis to three additional gatemon devices reveals distinct channel-opening patterns, showing the ability of this approach to characterize different transmission distributions across devices (see Supplemental Material~\cite{SM}).

These results demonstrate that low-order spectroscopic nonlinearities can distinguish different channel-opening scenarios without explicitly reconstructing the individual transmissions.

\section{Junction length}

The higher excited states of the gatemon probe details of the junction energy-phase relation beyond the leading short-junction approximation \cite{fatemi2025nonlinearity}. We therefore use the multi-transition spectrum to examine how finite-length corrections affect the reconstructed transmission channels.

We fit the spectra shown in Fig.~\ref{fig:anh_f2}(a) using the finite-length energy--phase relation derived in Ref.~\cite{fatemi2025nonlinearity} (see Supplemental Material~\cite{SM}). The model introduces a dimensionless length $\ell=L/\xi$, where $L$ is the junction length and $\xi$ the coherence length, and an overall Josephson energy scale $E_{J,\mathrm{scale}}$. We assume a common $\ell$ across all channels and gate voltages and fix $E_C/h=\SI{200}{MHz}$. The nominal fit yields $\ell\simeq0.05$ and $E_{J,\mathrm{scale}}/h=\SI{47.64}{GHz}$. Taking the geometrical junction length measured by SEM, $L\simeq\SI{270}{nm}$, and $\Delta/h=\SI{43}{GHz}$, we obtain an effective coherence length $\xi_{\mathrm{eff}}\simeq\SI{5.4}{\mu m}$ and Fermi velocity $v_{F,\mathrm{eff}}=\Delta\xi_{\mathrm{eff}}/\hbar\simeq\SI{1.5e6}{m/s}$. This is comparable to the value reported for highly populated InAs nanowires~\cite{abay2014charge}, but considerably larger than velocities considered in low-density regimes~\cite{junger2019spectroscopy}.

\begin{figure}[t!]
\centering
\includegraphics{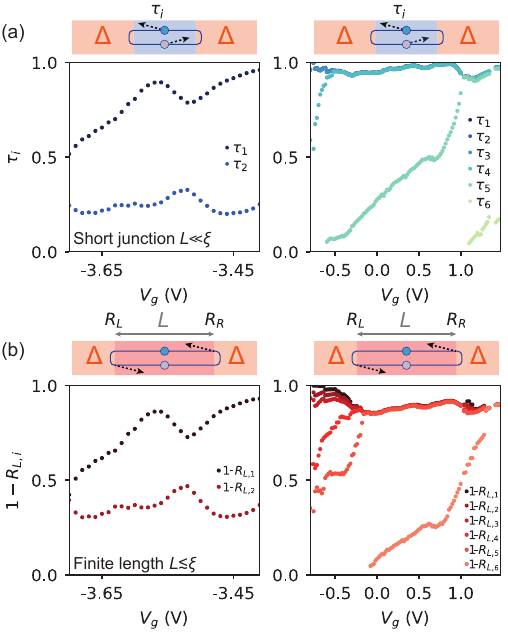}
\caption{
Comparison between short-junction and finite-length reconstructions.
(a) Channel transmissions $\tau_i$ obtained from the short-junction model (Eq.~\ref{eq:ssms_potential}). (b) Effective channel transmissions, $1-R_{L,i}$, extracted from the finite-length S--Sm--S model. Both models contain two channels in the low-frequency regime (left), while the high-frequency regime (right) involves four to six channels in (a) and five to six in (b), with several overlapping near unit transmission. Both models recover a predominantly sequential channel opening, although the extracted transmissions and channel counts differ.
\label{fig:anh_f4}}
\end{figure}

Figure~\ref{fig:anh_f4} compares the channel transmissions obtained from the short-junction and finite-length models, shown in Figs.~\ref{fig:anh_f4}(a) and \ref{fig:anh_f4}(b), respectively. 
In the low-frequency regime, the higher-transmission channel remains nearly unchanged, whereas the lower-transmission channel follows a similar gate dependence but is shifted in magnitude, indicating greater sensitivity to the assumed energy--phase relation. At higher frequencies, both models exhibit a predominantly sequential opening of the weak link, although they differ in the initial channel structure: four appreciably transmitting channels in the short-junction model compared with five in the finite-length model. Thus, while the inferred sequential evolution is robust, the absolute channel count and individual transmission values remain model dependent.

The assumption of a common effective junction length is a simplification, as different subbands can have distinct, gate-dependent Fermi velocities and coherence lengths~\cite{antipov2018effects}. We attempted to account for this by allowing independent effective lengths for each channel, including gate-dependent values, but the additional parameters could not be reliably constrained, even in the two-channel regime. We therefore retain a single effective length as a minimal description. More general approaches incorporating frequency-dependent channel transmissions beyond the short-junction limit have recently been developed~\cite{akhmerov2026transmission}, but their application to our data lies beyond the scope of this work. Nevertheless, the qualitative channel trajectories remain robust under moderate variations of the global fit parameters (see Supplemental Material~\cite{SM}).

\section{Conclusions}

In summary, we have used multilevel gatemon spectroscopy, resolving transitions up to $f_{05}/5$, to extract the transmission-channel structure of a semiconductor--superconductor Josephson junction. Fitting the full spectrum resolves two smoothly evolving channels in the low-frequency regime and reveals a predominantly sequential opening of additional channels at higher frequencies, with reconstructions involving up to six transmitting modes. Moreover, we derive analytical relations connecting the qubit frequency and anharmonicities to the first three transmission power sums, allowing collective and sequential channel-opening scenarios to be distinguished without explicitly fitting individual transmissions.

We further assess the robustness of the reconstructed channel structure using a finite-length junction energy-phase relation. The fit yields an effective junction length $L/\xi\simeq0.05$, consistent with operation near the short-junction limit and the absence of pronounced long-junction signatures in the measured anharmonicities~\cite{fatemi2025nonlinearity}. Although the individual transmissions and channel count remain model dependent, the main features of the channel evolution are preserved.

These results establish multilevel gatemon spectroscopy as a probe of the microscopic properties of semiconductor--superconductor Josephson junctions, revealing gate-dependent Andreev transport beyond what is accessible from the lowest qubit transitions alone and providing experimentally constrained parameters for modeling hybrid superconducting qubits.

\begin{acknowledgments}
\textit{Acknowledgements}---We gratefully acknowledge nanowire growth from Peter Krogstrup and useful discussions with Andr\'as Gyenis. This research was supported by the Novo Nordisk Foundation (grant no. NNF22SA0081175), the NNF Quantum Computing Programme (NQCP), Villum Foundation through a Villum Young Investigator grant (grant no. 37467), the Innovation Fund Denmark (grant no. 2081-00013B, DanQ), the U.S. Army Research Office (grant no. W911NF-22-1-0042, NHyDTech), by the European Union through an ERC Starting Grant, (grant no. 101077479, NovADePro), and by the Carlsberg Foundation (grant no. CF21-0343).
L.B. acknowledges support of the European Research Council (ERC) under the European Union’s Horizon 2020 research and innovation programme (Grant Agreement No. 947707).
Any opinions, findings, conclusions or recommendations expressed in this material are those of the author(s) and do not necessarily reflect the views of Army Research Office or the US Government. 
Views and opinions expressed are those of the author(s) only and do not necessarily reflect those of the European Union or the European Research Council. Neither the European Union nor the granting authority can be held responsible for them. 
Finally, we gratefully acknowledge Helle Grunnet, Sune Petersen and Lena Jacobsen for program management support. 
\end{acknowledgments}

\appendix
\setcounter{figure}{0}
\renewcommand{\thefigure}{S\arabic{figure}}

\setcounter{table}{0}
\renewcommand{\thetable}{S\arabic{table}}

\nocite{*}

\bibliography{references}

\begin{thebibliography}{4}%
\makeatletter
\providecommand \@ifxundefined [1]{%
 \@ifx{#1\undefined}
}%
\providecommand \@ifnum [1]{%
 \ifnum #1\expandafter \@firstoftwo
 \else \expandafter \@secondoftwo
 \fi
}%
\providecommand \@ifx [1]{%
 \ifx #1\expandafter \@firstoftwo
 \else \expandafter \@secondoftwo
 \fi
}%
\providecommand \natexlab [1]{#1}%
\providecommand \enquote  [1]{``#1''}%
\providecommand \bibnamefont  [1]{#1}%
\providecommand \bibfnamefont [1]{#1}%
\providecommand \citenamefont [1]{#1}%
\providecommand \href@noop [0]{\@secondoftwo}%
\providecommand \href [0]{\begingroup \@sanitize@url \@href}%
\providecommand \@href[1]{\@@startlink{#1}\@@href}%
\providecommand \@@href[1]{\endgroup#1\@@endlink}%
\providecommand \@sanitize@url [0]{\catcode `\\12\catcode `\$12\catcode `\&12\catcode `\#12\catcode `\^12\catcode `\_12\catcode `\%12\relax}%
\providecommand \@@startlink[1]{}%
\providecommand \@@endlink[0]{}%
\providecommand \url  [0]{\begingroup\@sanitize@url \@url }%
\providecommand \@url [1]{\endgroup\@href {#1}{\urlprefix }}%
\providecommand \urlprefix  [0]{URL }%
\providecommand \Eprint [0]{\href }%
\providecommand \doibase [0]{https://doi.org/}%
\providecommand \selectlanguage [0]{\@gobble}%
\providecommand \bibinfo  [0]{\@secondoftwo}%
\providecommand \bibfield  [0]{\@secondoftwo}%
\providecommand \translation [1]{[#1]}%
\providecommand \BibitemOpen [0]{}%
\providecommand \bibitemStop [0]{}%
\providecommand \bibitemNoStop [0]{.\EOS\space}%
\providecommand \EOS [0]{\spacefactor3000\relax}%
\providecommand \BibitemShut  [1]{\csname bibitem#1\endcsname}%
\let\auto@bib@innerbib\@empty
\bibitem [{\citenamefont {Larsen}\ \emph {et~al.}(2015)\citenamefont {Larsen}, \citenamefont {Petersson}, \citenamefont {Kuemmeth}, \citenamefont {Jespersen}, \citenamefont {Krogstrup}, \citenamefont {Nyg{\aa{}}rd},\ and\ \citenamefont {Marcus}}]{larsen2015semiconductor}%
  \BibitemOpen
  \bibfield  {author} {\bibinfo {author} {\bibfnamefont {T.~W.}\ \bibnamefont {Larsen}}, \bibinfo {author} {\bibfnamefont {K.~D.}\ \bibnamefont {Petersson}}, \bibinfo {author} {\bibfnamefont {F.}~\bibnamefont {Kuemmeth}}, \bibinfo {author} {\bibfnamefont {T.~S.}\ \bibnamefont {Jespersen}}, \bibinfo {author} {\bibfnamefont {P.}~\bibnamefont {Krogstrup}}, \bibinfo {author} {\bibfnamefont {J.}~\bibnamefont {Nyg{\aa{}}rd}},\ and\ \bibinfo {author} {\bibfnamefont {C.~M.}\ \bibnamefont {Marcus}},\ }\bibfield  {title} {\bibinfo {title} {Semiconductor-nanowire-based superconducting qubit},\ }\href {https://doi.org/10.1103/PhysRevLett.115.127001} {\bibfield  {journal} {\bibinfo  {journal} {Phys. Rev. Lett.}\ }\textbf {\bibinfo {volume} {115}},\ \bibinfo {pages} {127001} (\bibinfo {year} {2015})}\BibitemShut {NoStop}%
\bibitem [{\citenamefont {Feldstein-Bofill}\ \emph {et~al.}(2026)\citenamefont {Feldstein-Bofill}, \citenamefont {Jakobsen}, \citenamefont {Shagalov}, \citenamefont {Sun}, \citenamefont {Wied}, \citenamefont {Singh}, \citenamefont {Kringh{\o}j}, \citenamefont {Hastrup}, \citenamefont {Gyenis}, \citenamefont {Flensberg} \emph {et~al.}}]{feldstein2026controlled}%
  \BibitemOpen
  \bibfield  {author} {\bibinfo {author} {\bibfnamefont {D.}~\bibnamefont {Feldstein-Bofill}}, \bibinfo {author} {\bibfnamefont {L.~U.}\ \bibnamefont {Jakobsen}}, \bibinfo {author} {\bibfnamefont {K.}~\bibnamefont {Shagalov}}, \bibinfo {author} {\bibfnamefont {Z.}~\bibnamefont {Sun}}, \bibinfo {author} {\bibfnamefont {C.}~\bibnamefont {Wied}}, \bibinfo {author} {\bibfnamefont {S.}~\bibnamefont {Singh}}, \bibinfo {author} {\bibfnamefont {A.}~\bibnamefont {Kringh{\o}j}}, \bibinfo {author} {\bibfnamefont {J.}~\bibnamefont {Hastrup}}, \bibinfo {author} {\bibfnamefont {A.}~\bibnamefont {Gyenis}}, \bibinfo {author} {\bibfnamefont {K.}~\bibnamefont {Flensberg}}, \emph {et~al.},\ }\bibfield  {title} {\bibinfo {title} {Controlled parity of cooper pair tunneling in a hybrid superconducting qubit},\ }\href@noop {} {\bibfield  {journal} {\bibinfo  {journal} {Nature Communications}\ } (\bibinfo {year} {2026})}\BibitemShut {NoStop}%
\bibitem [{\citenamefont {Fatemi}\ \emph {et~al.}(2025)\citenamefont {Fatemi}, \citenamefont {Kurilovich}, \citenamefont {Akhmerov},\ and\ \citenamefont {Van~Heck}}]{fatemi2025nonlinearity}%
  \BibitemOpen
  \bibfield  {author} {\bibinfo {author} {\bibfnamefont {V.}~\bibnamefont {Fatemi}}, \bibinfo {author} {\bibfnamefont {P.}~\bibnamefont {Kurilovich}}, \bibinfo {author} {\bibfnamefont {A.~R.}\ \bibnamefont {Akhmerov}},\ and\ \bibinfo {author} {\bibfnamefont {B.}~\bibnamefont {Van~Heck}},\ }\bibfield  {title} {\bibinfo {title} {Nonlinearity of transparent sns weak links decreases sharply with length},\ }\href@noop {} {\bibfield  {journal} {\bibinfo  {journal} {SciPost Physics}\ }\textbf {\bibinfo {volume} {18}},\ \bibinfo {pages} {091} (\bibinfo {year} {2025})}\BibitemShut {NoStop}%
\bibitem [{\citenamefont {Feldstein-Bofill}\ \emph {et~al.}(2025)\citenamefont {Feldstein-Bofill}, \citenamefont {Sun}, \citenamefont {Wied}, \citenamefont {Singh}, \citenamefont {Isakov}, \citenamefont {Kr{\o}jer}, \citenamefont {Hastrup}, \citenamefont {Gyenis},\ and\ \citenamefont {Kjaergaard}}]{feldstein2025gatemon}%
  \BibitemOpen
  \bibfield  {author} {\bibinfo {author} {\bibfnamefont {D.}~\bibnamefont {Feldstein-Bofill}}, \bibinfo {author} {\bibfnamefont {Z.}~\bibnamefont {Sun}}, \bibinfo {author} {\bibfnamefont {C.}~\bibnamefont {Wied}}, \bibinfo {author} {\bibfnamefont {S.}~\bibnamefont {Singh}}, \bibinfo {author} {\bibfnamefont {B.~D.}\ \bibnamefont {Isakov}}, \bibinfo {author} {\bibfnamefont {S.}~\bibnamefont {Kr{\o}jer}}, \bibinfo {author} {\bibfnamefont {J.}~\bibnamefont {Hastrup}}, \bibinfo {author} {\bibfnamefont {A.}~\bibnamefont {Gyenis}},\ and\ \bibinfo {author} {\bibfnamefont {M.}~\bibnamefont {Kjaergaard}},\ }\bibfield  {title} {\bibinfo {title} {Gatemon qubit revisited for improved reliability and stability},\ }\href@noop {} {\bibfield  {journal} {\bibinfo  {journal} {Physical Review Applied}\ }\textbf {\bibinfo {volume} {24}},\ \bibinfo {pages} {044099} (\bibinfo {year} {2025})}\BibitemShut {NoStop}%
\end{thebibliography}%

\end{document}


\preprint{APS/123-QED}

\title{Supplementary Material: \\ Andreev Spectroscopy via Higher levels of a Superconducting Gatemon Qubit}

\author{David Feldstein-Bofill}
\email{david.bofill@nbi.ku.dk}
\affiliation{NNF Quantum Computing Programme, Niels Bohr Institute, University of Copenhagen, Denmark}

\author{Zhenhai Sun}
\affiliation{NNF Quantum Computing Programme, Niels Bohr Institute, University of Copenhagen, Denmark}

\author{Ksenia Shagalov}
\affiliation{NNF Quantum Computing Programme, Niels Bohr Institute, University of Copenhagen, Denmark}

\author{Shikhar Singh}
\affiliation{NNF Quantum Computing Programme, Niels Bohr Institute, University of Copenhagen, Denmark}

\author{Jacob Hastrup}
\affiliation{NNF Quantum Computing Programme, Niels Bohr Institute, University of Copenhagen, Denmark}

\author{Landry Bretheau}
\affiliation{Laboratoire de Physique de la Mati\`ere condens\'ee, CNRS, École polytechnique, Institut Polytechnique de Paris, 91120 Palaiseau, France}

\author{Valla Fatemi}
\affiliation{School of Applied and Engineering Physics, Cornell University, Ithaca, NY, 14853, USA}

\author{Svend Krøjer}
\affiliation{NNF Quantum Computing Programme, Niels Bohr Institute, University of Copenhagen, Denmark}

\author{Morten Kjaergaard}
\email{mkjaergaard@nbi.ku.dk}
\affiliation{NNF Quantum Computing Programme, Niels Bohr Institute, University of Copenhagen, Denmark}

\date{\today}

\maketitle

\renewcommand{\thesection}{S\arabic{section}}
\renewcommand{\thesubsection}
{\thesection.\arabic{subsection}}
\makeatother

\setcounter{tocdepth}{2}
\tableofcontents

\renewcommand{\thefigure}{S\arabic{figure}}
\setcounter{figure}{0}

\renewcommand{\thetable}{S\arabic{table}}
\setcounter{table}{0}

\section{Theory analysis}
\label{sec:supp_theory}

\subsection{Andreev Energy of a Josephson weak link in the large-coupling and very short junction limit}

We first consider the Josephson energy of a superconducting weak link in the limit where the semiconductor degrees of freedom are strongly hybridized with the superconducting electrodes. This corresponds to the large-coupling regime $\Gamma \gg \Delta$, where $\Gamma$ is the coupling energy between the weak link and the superconducting electrodes, and $\Delta$ is the induced superconducting gap. We also assume that the junction is short compared to the superconducting coherence length, $L \ll \xi = \frac{\hbar v_F}{\Delta}$, where $L$ is the junction length and $v_F$ is the Fermi velocity in the weak link.

In this limit, the energy-phase relation of a single conduction channel with transmission probability $\tau$ is described by the Andreev bound-state spectrum
\begin{equation}
E_{A} =  \Delta \sqrt{1 - \tau \sin^2(\phi/2)}.
\end{equation}

Here $\phi$ is the superconducting phase difference across the junction. The particle-hole-conjugate Andreev levels have
energies $\pm E_A(\phi)$. The corresponding four many-body states have energies $-E_A$, $0$, $0$, and $+E_A$, associated with the empty, singly occupied (spin-up and spin-down), and doubly occupied configurations, respectively.

At zero temperature and in the even-parity ground state, the negative branch is occupied. Generalizing to $N$ independent conduction channels, the Josephson contribution to the ground-state energy is

\begin{equation}
U_{\mathrm{S-Sm-S}}(\phi) = -\Delta \sum_{i} \sqrt{1 - \tau_i \sin^2(\phi/2)}
\end{equation}
where we consider $N$ conduction channels of transmissions $\{\tau_i\}_{1\le i \le N}$.

The gatemon Hamiltonian is obtained by combining the Josephson energy of the weak link with the electrostatic charging energy. The Hamiltonian is given by

\begin{equation}
\label{eq:ham_gat}
    H=4 E_C  (n-n_g)^2+U_{\mathrm{S-Sm-S}}(\phi),
\end{equation}

where $E_C=e^2/(2C)$ is the charging energy, $n$ and $\phi$ are canonically conjugate operators satisfying $[\phi,n]=i$, and $n_g$ is the offset charge.

We now expand the Josephson potential around its minimum at $\phi=0$. The goal is to express the weak-link potential in a form analogous to the usual transmon expansion, but with coefficients that depend explicitly on the transmission eigenvalues $\tau_i$.

\begin{equation}
U_{\mathrm{S-Sm-S}} = -\Delta \Bigg[
    N - \frac{1}{8} \sum_i \tau_i \phi ^2
    + \frac{1}{96} \sum_i \tau_i\big(1 - \frac{3}{4} \tau_i \big) \phi ^4 
    - \frac{1}{2880} \sum_i \tau_i\Big(1 -\frac{15}{4}\tau_i \big(1- \frac{3}{4} \tau_i \big) \Big) \phi ^6 + \mathcal{O}(\phi^8)\Bigg]
\end{equation}

Substituting this expansion into the Josephson energy and then rewriting this expansion in the standard oscillator form, gives

\begin{equation}
    U_{\mathrm{S-Sm-S}}(\phi)
    =
    -N\Delta
    +
    E_J \frac{\phi^2}{2}
    +
    \epsilon_4 \frac{\phi^4}{24}
    +
    \epsilon_6 \frac{\phi^6}{720}
    +
    \cdots .
\end{equation}

This allows us to identify the effective quadratic Josephson energy and the higher-order nonlinear coefficients. The coefficient of $\phi^2$ is $\frac{\Delta}{8}\sum_i \tau_i$. Comparing this to $E_J\phi^2/2$, we obtain $E_J=\frac{\Delta}{4}\sum_i \tau_i$. Here $E_J$ denotes the effective harmonic Josephson energy, defined by the curvature of the Andreev potential at $\phi=0$, not an independently tunable tunnel-junction Josephson energy.

Equivalently,
\begin{equation}
\label{eq:ej_def}
    \sum_i \tau_i=\frac{4E_J}{\Delta}.
\end{equation}

Thus, the harmonic part of the gatemon potential is controlled by the first power sum of the channel transmissions.

The coefficient of $\phi^4$ is
\begin{equation}
\label{eq:f1}
\epsilon_4 = -\frac{\Delta}{4} \sum_i \tau_i \big(1 - \frac{3}{4} \tau_i \big) = -E_J + \Delta \frac{3}{16} \sum_i \tau_i ^2 
   = - E_J \Big(1 - \frac{3\sum_i \tau_i ^2}{4\sum_i \tau_i}  \Big) = -E_J F_1
\end{equation}

where we define the dimensionless factor

\begin{equation}
{F_1=1 - \frac{3\sum_i \tau_i ^2}{4\sum_i \tau_i}
   }
\end{equation}

Equation~\ref{eq:f1} can also be inverted to express the second power sum in terms of $E_J$ and $F_1$:

\begin{equation}
    \label{eq:sum_squared_pre}
    \sum_i \tau_i^2
    =
    \frac{16E_J}{3\Delta}
    \left(
    1-F_1
    \right).
\end{equation}

The coefficient of $\phi^6$ is
\begin{equation}
\epsilon_6 = \frac{\Delta}{4} \sum_i \tau_i\Big(1 -\frac{15}{4}\tau_i \big(1- \frac{3}{4} \tau_i \big) \Big)
    = E_J - \frac{\Delta}{4} \frac{15}{4} \Big( \sum_i \tau_i ^2 - \frac{3}{4} \sum_i \tau_i ^3 \Big)
    = E_J F_2
\end{equation}

where
\begin{equation}
    F_2=1-\frac{15\sum_i \tau_i^2}{4\sum_i \tau_i}+\frac{45\sum_i \tau_i^3}{16\sum_i \tau_i}.
\end{equation}

Solving for $\sum_i\tau_i^3$ and using the definition of $E_J$ and $F_1$, we obtain
\begin{equation}
    \label{eq:transmission_cube_pre}
    \sum_i \tau_i^3=\frac{64E_J}{45\Delta}\left[5(1-F_1)-(1-F_2)\right].
\end{equation}

Thus, the expanded Josephson Hamiltonian can be written as

\begin{equation}
    U_{\mathrm{S-Sm-S}}(\phi) = -N\Delta + E_J \frac{\phi ^2}{2} - E_J F_1 \frac{\phi ^4}{24} + E_J F_2 \frac{\phi ^6}{720}
\end{equation}

\subsection{Quantization in the transmon regime}

We now quantize the Hamiltonian in Eq.~\ref{eq:ham_gat}. The quadratic part defines a harmonic oscillator with plasma frequency
\begin{equation}
    h f_p = \sqrt{8E_JE_C}.
\end{equation}

The phase operator is expressed in terms of harmonic-oscillator ladder operators as
\begin{equation}
    \phi=\left(\frac{2E_C}{E_J}\right)^{1/4}\left(a+a^\dagger\right).
\end{equation}

Substituting this into the quartic and sextic terms gives

\begin{equation}
    H= - N\Delta + \sqrt{8 E_J E_C} \Big(a^\dagger a + \frac{1}{2}\Big) 
    -\frac{E_C}{12} F_1 (a+a^\dagger)^4
    +\frac{E_C}{360} \sqrt{\frac{2 E_C}{E_J}} F_2 (a+a^\dagger)^6
\end{equation}

The first term is a constant energy offset which cancels when calculating transition frequencies. The second term gives equally spaced harmonic-oscillator levels. The quartic and sextic terms produce the anharmonicity of the gatemon spectrum. We treat the quartic and sextic terms perturbatively in the transmon regime ($E_J \gg E_C$). We define the small parameter $\lambda=\sqrt{\frac{E_C}{8E_J}}$. The following results are kept up to order $\lambda^2$.

\subsection{Perturbation theory}

We first list the diagonal matrix elements required for first-order perturbation theory. For the quartic term,

\begin{align}
    \langle n|(a+a^\dagger)^4|n\rangle&=3\left(2n^2+2n+1\right)\equiv 3 P_1(n).
\end{align}

which we define as $P_1(n)$. Therefore, the first-order correction from the quartic term is
\begin{equation}
    \delta E_n^{(4,1)} = -\frac{E_C}{12} F_1 \langle n| (a+a^\dagger)^4 |n \rangle  = -\frac{E_C}{4}F_1 P_1(n)
\end{equation}

For the sextic term,

\begin{align}
    \langle n|(a+a^\dagger)^6|n\rangle&=5\left(4n^3+6n^2+8n+3\right)\equiv 5P_2(n).
\end{align}

The first-order correction from the sextic term is then

\begin{equation}
    \delta E_n^{(6,1)} = \frac{E_C}{360} \sqrt{\frac{2 E_C}{E_J}} F_2 \langle n| (a+a^\dagger)^6 |n \rangle  = \frac{E_C}{72} \sqrt{\frac{2 E_C}{E_J}} F_2 P_2(n)
\end{equation}

The quartic term also gives a second-order correction of the same order in $\lambda$ as the first-order sextic correction. This correction is
\begin{equation}
    \delta E_n^{(4,2)}=\frac{E_C^2F_1^2}{12^2\sqrt{8E_JE_C}}\sum_{m\neq n}\frac{\left|\langle m|(a+a^\dagger)^4|n\rangle\right|^2}{n-m}.
\end{equation}
The only nonzero off-diagonal matrix elements connect states with $m=n\pm2$ and $m=n\pm4$:
\begin{align}\langle n+2|(a+a^\dagger)^4|n\rangle&=2(2n+3)\sqrt{(n+1)(n+2)},\\\langle n-2|(a+a^\dagger)^4|n\rangle&=2(2n-1)\sqrt{(n-1)n},\\\langle n+4|(a+a^\dagger)^4|n\rangle&=\sqrt{(n+1)(n+2)(n+3)(n+4)},\\\langle n-4|(a+a^\dagger)^4|n\rangle&=\sqrt{(n-3)(n-2)(n-1)n}.
\end{align}

Carrying out the sum gives
\begin{equation}
    \sum_{m\ne n}\frac{\left|\langle m|(a+a^\dagger)^4|n\rangle\right|^2}{n-m} =-2(2n+1)( 17n^2+17n+21) \equiv P_3(n).
\end{equation}

Thus,
\begin{equation}
    \delta E_n^{(4,2)}=E_C\left(\frac{F_1}{24}\right)^2\sqrt{\frac{2E_C}{E_J}}P_3(n).
\end{equation}

Combining the harmonic energy and all perturbative corrections gives

\begin{equation}
    E_n=\sqrt{8 E_J E_C} \Big(n + \frac{1}{2}\Big)
    -\frac{E_C}{4}F_1 P_1(n) 
    + \frac{E_C}{72} \sqrt{\frac{2 E_C}{E_J}} \Big(
    F_2 P_2(n) + \frac{F_1 ^2}{8} P_3(n) \Big)
\end{equation}

Equivalently, using $\lambda=\sqrt{\frac{E_C}{8E_J}}$, this can be written as

\begin{equation}
    \label{eq:en_lev}
    E_n=\sqrt{8 E_J E_C} \Bigg( 
    \Big(n + \frac{1}{2}\Big)
    -\frac{\lambda}{4} F_1 P_1(n)
    + \frac{\lambda^2}{18} \Big(F_2 P_2(n) + \frac{F_1 ^2}{8} P_3(n) \Big)
    \Bigg)
\end{equation}

This expression is valid in the transmon regime $\lambda\ll1$ and for the low-lying energy levels.

\subsection{Transition frequencies and anharmonicities}

We define the transition energy between neighboring levels as $\delta E_n = E_n-E_{n-1}=hf_{n-1,n}$. Then, using Eq.~\ref{eq:en_lev}, we obtain

\begin{equation}
    \label{eq:transition_lev}
    \delta E_n = \sqrt{8 E_J E_C} - E_C F_1 n 
    + \frac{E_C}{6} \sqrt{\frac{2 E_C}{E_J}} \Bigg(
    F_2 \Big(n^2+\frac{1}{2}\Big) - F_1 ^2 \Big(\frac{17}{8}n^2+\frac{7}{8}\Big) \Bigg)
\end{equation}

The qubit transition corresponds to $n=1$, so $\delta E_1=h f_{01}$. Therefore, 

\begin{equation}
    \delta E_1 = h f_{01} = \sqrt{8 E_J E_C} -E_C F_1 
    + \frac{E_C}{4} \sqrt{\frac{2 E_C}{E_J}} 
    \Big(F_2 - 2 F_1 ^2 \Big)
\end{equation}

We define the neighboring-transition anharmonicities as $\alpha_{012}=\delta E_2-\delta E_1 =h(f_{12}-f_{01})$, $
\alpha_{123}=\delta E_3-\delta E_2=h(f_{23}-f_{12})$. Hence, using Eq.~\ref{eq:transition_lev}, we find 

\begin{equation}
    \alpha_{012} = \delta E_2 - \delta E_1 
    = -E_C F_1 
    + \frac{E_C}{2} \sqrt{\frac{2 E_C}{E_J}} 
    \Big(F_2 - \frac{17}{8} F_1 ^2 \Big)
\end{equation}

and 

\begin{equation}
    \alpha_{123} = \delta E_3 - \delta E_2 
    = -E_C F_1 
    + \frac{E_C}{6} \sqrt{\frac{2 E_C}{E_J}} 
    \Big(5 F_2 - \frac{85}{8} F_1 ^2 \Big) 
\end{equation}

\subsection{Extraction of transmission power sums}

We now relate the experimentally measurable quantities
$f_{01}$, $\alpha_{012}$, and $\alpha_{123}$ to the
transmission power sums.

To leading order in the perturbative expansion,
\begin{equation}
hf_{01}\simeq\sqrt{8E_JE_C}-E_CF_1,
\qquad
\alpha_{012}\simeq-E_CF_1.
\end{equation}
Solving for $E_J$ gives
\begin{equation}
\label{eq:ej_anh}
E_J\simeq\frac{(hf_{01}-\alpha_{012})^2}{8E_C}.
\end{equation}

Therefore, combining Eq.~\ref{eq:ej_def} with
Eq.~\ref{eq:ej_anh}, we obtain
\begin{equation}
\boxed{
S_1\equiv\sum_i\tau_i
\simeq\frac{(hf_{01}-\alpha_{012})^2}
{2\Delta E_C}.
}
\end{equation}

Similarly, using Eq.~\ref{eq:sum_squared_pre}
and substituting the expressions for $E_J$
and $F_1$, we find
\begin{equation}
\boxed{
S_2\equiv\sum_i\tau_i^2
\simeq\frac{2}{3}
\left(1+\frac{\alpha_{012}}{E_C}\right)
\frac{(hf_{01}-\alpha_{012})^2}{\Delta E_C}.
}
\end{equation}

To access the third power sum, we retain the
second-order terms in $\lambda$. The difference
between the two anharmonicities gives
\begin{equation}
\alpha_{123}-\alpha_{012}
=\frac{E_C}{3}\sqrt{\frac{2E_C}{E_J}}
\left(F_2-\frac{17}{8}F_1^2\right).
\end{equation}

Solving for $F_2$ gives
\begin{equation}
\begin{aligned}
F_2
&=\frac{3(\alpha_{123}-\alpha_{012})}
{4\lambda E_C}+\frac{17}{8}F_1^2\simeq
\frac{3(\alpha_{123}-\alpha_{012})}{E_C}
\sqrt{\frac{E_J}{2E_C}}
+\frac{17}{8}
\left(\frac{\alpha_{012}}{E_C}\right)^2.
\end{aligned}
\end{equation}

Hence, using Eq.~\ref{eq:transmission_cube_pre}
and substituting $E_J$, $F_1$, and $F_2$,
we obtain
\begin{equation}
\boxed{
\begin{aligned}
S_3\equiv\sum_i\tau_i^3
&\simeq\frac{32}{45}
\frac{(hf_{01}-\alpha_{012})^2}
{\Delta E_C}\Bigg[
1+\frac{5}{4}\frac{\alpha_{012}}{E_C}+\frac{3}{16}
\frac{\alpha_{123}-\alpha_{012}}{E_C}
\frac{hf_{01}-\alpha_{012}}{E_C}+\frac{17}{32}
\left(\frac{\alpha_{012}}{E_C}\right)^2
\Bigg].
\end{aligned}
}
\end{equation}

\subsection{Validity of the perturbative approximation}

The analytical expressions derived above provide a direct connection between the measured transition frequencies and the transmission power sums $S_k=\sum_i\tau_i^k$. To assess the accuracy of these expressions, we compare the reconstructed moments with their exact values for prescribed channel configurations. We consider two limiting scenarios involving five channels: sequential opening, where each channel reaches unit transmission before the next begins to open, and collective opening, where all channels increase simultaneously with equal transmission.

\begin{figure*}[t!]
\centering
\includegraphics{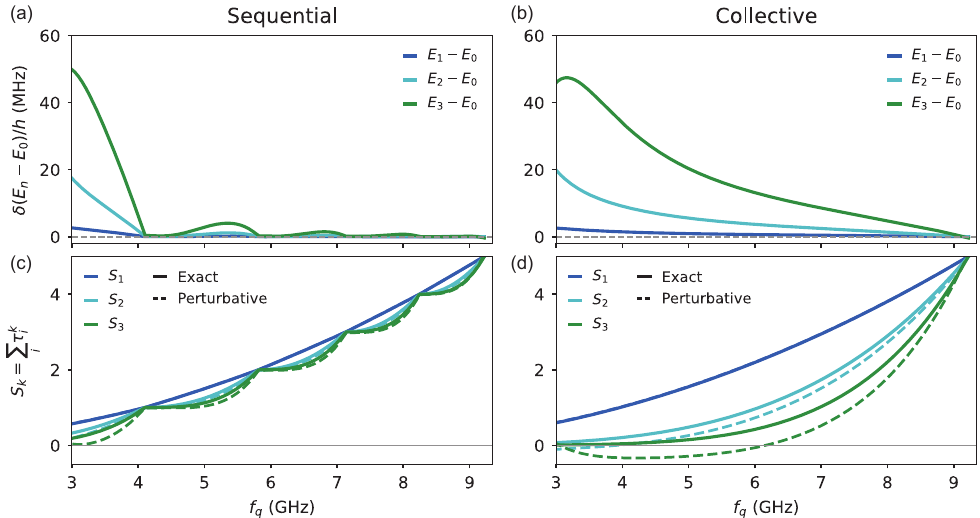}\caption{
Validity of the perturbative expressions used to extract the transmission power sums.
(a,b) Difference between the perturbative and numerically calculated excitation energies, $\delta(E_n-E_0)/h$, for the first three excited states, considering (a) sequential and (b) collective opening of five transmission channels. The numerical energies are obtained by diagonalizing the full short-junction gatemon Hamiltonian, while the perturbative energies are calculated using the expansion derived in this Supplemental Material. (c,d) Corresponding transmission power sums, $S_k=\sum_i\tau_i^k$, for $k=1,2,3$. Solid lines indicate the exact values calculated directly from the prescribed channel transmissions, while dashed lines show the values reconstructed by applying the perturbative extraction formulas to the numerically calculated transition frequencies. All calculations use $E_C/h=\SI{200}{MHz}$ and $\Delta/h=\SI{43}{GHz}$. The approximation improves with increasing qubit frequency and generally reproduces the power sums more accurately for sequential opening. Deviations become more pronounced for higher-order moments, particularly in the collective-opening regime, where the extracted third moment can become unphysical at low frequencies.
}\label{fig:validity_transmon}
\end{figure*}

For each configuration, we numerically diagonalize the full short-junction gatemon Hamiltonian and compare the resulting excitation energies with those obtained from the perturbative expansion. As shown in Fig.~\ref{fig:validity_transmon}(a),(b), the deviations increase for higher excited states and lower qubit frequencies, where the perturbative approximation becomes less accurate. The discrepancy also depends on the channel distribution: sequential opening produces pronounced minima in the error as individual channels reach unit transmission, whereas collective opening exhibits a smoother decrease with increasing qubit frequency.

We then apply the analytical extraction formulas to the numerically calculated transition frequencies and compare the resulting power sums with their exact values, calculated directly from the prescribed transmissions [Fig.~\ref{fig:validity_transmon}(c),(d)]. The first moment, $S_1$, is reproduced accurately in both scenarios. The higher moments exhibit larger deviations, particularly for collective opening at low qubit frequencies. This effect is most pronounced for $S_3$, whose extraction involves differences between higher-order anharmonicities and is therefore especially sensitive to the truncation of the perturbative expansion. In the collective-opening scenario, the reconstructed third moment can even become negative, indicating a breakdown of its validity in this regime. By contrast, the sequential-opening scenario shows substantially better agreement, with the reconstructed moments preserving the characteristic features associated with successive channel openings.

These results provide a basis for interpreting the transmission moments presented in Fig.~3 of the main text. The perturbative expressions capture the overall evolution of the channel distribution, particularly through $S_1$ and $S_2$, but the higher moments should be interpreted more cautiously, especially at low qubit frequencies and when several channels open collectively. In Fig.~3, the moments obtained directly from the measured spectrum show broadly similar trends to those calculated from the transmissions extracted by fitting the full Hamiltonian, although larger deviations are observed for $S_3$. The agreement supports the use of the analytical moments to identify qualitative channel-opening behavior, while the full numerical reconstruction remains essential for determining the individual channel transmissions.

\section{Peak extraction and Hamiltonian fitting}
\label{sec:supp_fitting}

\begin{figure*}[t!]
\centering
\includegraphics{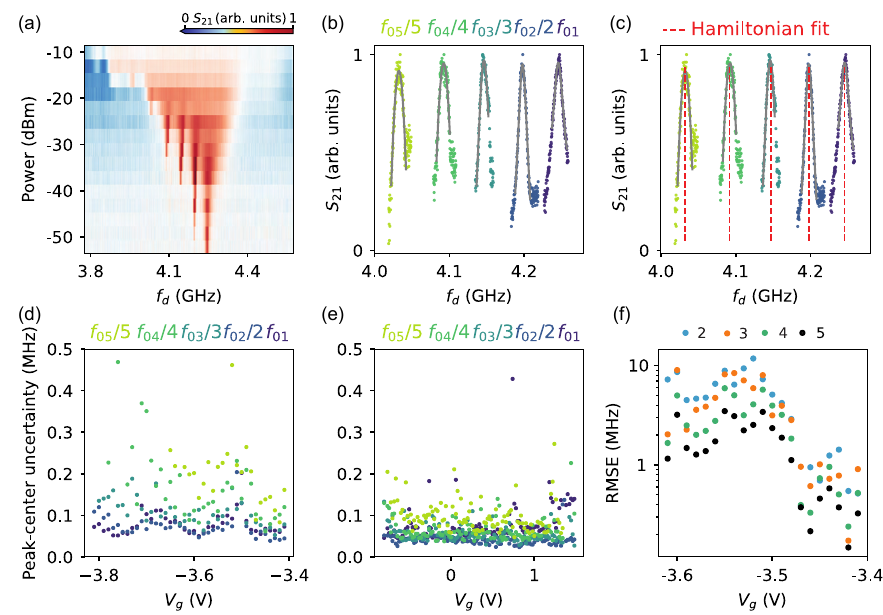}
\caption{(a)-(c) Example of the peak extraction and gatemon Hamiltonian fit at a fixed gate voltage. (a) Two-tone spectroscopy as a function of drive frequency and microwave power. The color scale shows the normalized transmission response $S_{21}$. (b) Power-averaged line cuts around the five observed multiphoton transitions, $f_{01}$, $f_{02}/2$, $f_{03}/3$, $f_{04}/4$, and $f_{05}/5$. Points show the normalized data and solid gray curves show Lorentzian fits used to extract the peak positions. (c) Same line cuts as in (b), with vertical dashed red lines indicating the transition frequencies obtained from the fitted gatemon Hamiltonian. (d,e) Statistical uncertainties of the Lorentzian peak centers, extracted from the fit covariance matrices, as a function of gate voltage in the (d) low- and (e) high-frequency regimes. (f) RMSE evaluated over all five measured transitions for two-channel reconstructions fitted using the lowest two, three, four, or five measured transitions.
}\label{fig:fit_analysis}
\end{figure*}

Figure~\ref{fig:fit_analysis} illustrates the procedure used to extract transition frequencies and fit the gatemon Hamiltonian at a representative gate voltage. For each value of $V_g$, we measure the two-tone response as a function of drive frequency $f_d$ and microwave drive power [Fig.~\ref{fig:fit_analysis}(a)]. Since different multiphoton transitions are most visible at different excitation powers, we select a power window around each transition and average the measured response over power. This produces one-dimensional line cuts for the observed transitions $f_{01}$, $f_{02}/2$, $f_{03}/3$, $f_{04}/4$, and, when visible, $f_{05}/5$ [Fig.~\ref{fig:fit_analysis}(b)].

Each peak is fitted independently with a Lorentzian line shape to determine its center frequency. The set of extracted peak positions at a fixed gate voltage forms the experimental transition vector
\begin{equation}
    \mathbf{f}^{\mathrm{exp}}(V_g)
    =
    \left(
    f_{01},
    \frac{f_{02}}{2},
    \frac{f_{03}}{3},
    \frac{f_{04}}{4},
    \frac{f_{05}}{5}
    \right),
\end{equation}
where missing or unreliable transitions are omitted from the fit. The use of $f_{0n}/n$ reflects that the observed peaks correspond to $n$-photon transitions driven at frequency $(E_n-E_0)/nh$.

We then compare the extracted transition frequencies with the eigenvalues of the gatemon Hamiltonian,
\begin{equation}
    H = 4E_C( n-n_g)^2 + U_{\mathrm{S-Sm-S}}(\phi),
\end{equation}
where the Josephson potential is parameterized by the channel transmissions $\{\tau_i\}$. For a given set of transmissions, numerical diagonalization gives the model transition frequencies
\begin{equation}
    f^{\mathrm{model}}_{0n}
    =
    \frac{E_n(\{\tau_i\})-E_0(\{\tau_i\})}{h}.
\end{equation}
The channel transmissions are obtained by minimizing the residual between the measured and calculated transition frequencies,
\begin{equation}
    \chi^2(V_g)
    =
    \sum_n
    \left[
    f^{\mathrm{exp}}_{0n}/n
    -
    \frac{E_n(\{\tau_i\})-E_0(\{\tau_i\})}{nh}
    \right]^2 ,
\end{equation}
with the sum taken over the transitions included at that gate voltage.

Figure~\ref{fig:fit_analysis}(c) shows the result of this procedure for the same line cuts as in Fig.~\ref{fig:fit_analysis}(b). The gray curves are the Lorentzian fits used only to extract the experimental peak positions, whereas the vertical dashed red lines are the transition frequencies predicted by the fitted gatemon Hamiltonian. Their agreement shows that a single set of channel transmissions reproduces the measured multi-transition spectrum at this gate voltage.

The statistical uncertainties of the extracted peak centers, obtained from the Lorentzian fit covariance matrices, are shown in Figs.~\ref{fig:fit_analysis}(d,e) for the low- and high-frequency regimes, respectively. To assess the influence of the number of measured transitions on the reconstruction, we repeat the two-channel fit using only the first $N=2,3,4$, or $5$ transitions, while evaluating the RMSE over all five measured transitions [Fig.~\ref{fig:fit_analysis}(f)]. Including higher-order transitions generally reduces the reconstruction error, indicating that these additional spectral features provide useful constraints on the channel transmissions without increasing the number of channels in the model.

In the high-frequency regime, we use an adaptive fitting procedure to determine the number of transmission channels. Starting with four channels, we progressively increase their number up to six, selecting the smallest number that achieves a root-mean-square error (RMSE) below $\SI{1.5}{MHz}$. This criterion is applied to the measured multiphoton drive frequencies, with the global parameters fixed at $E_C/h=\SI{200}{MHz}$ and $\Delta/h=\SI{43}{GHz}$. Of the 110 gate voltages analyzed, 93 are adequately described by four or five channels, while the remaining 17 require six-channel configurations to satisfy this criterion.

To assess the stability of the reconstruction, we repeat the optimization using different initial transmission configurations. The fits converge to consistent channel trajectories, without imposing explicit smoothness constraints across gate voltage. 

\section{Robustness to global circuit parameters}

The channel reconstruction depends on the global circuit parameters $E_C$ and $\Delta$, which set the charging energy and the induced superconducting gap in the gatemon Hamiltonian. Since these two parameters are partially correlated in the spectral fit, more than one compensated pair can give comparably low residuals. We therefore tested the robustness of the extracted channel transmissions by repeating the reconstruction for representative parameter choices around the nominal fit.

\begin{figure*}[t!]
\centering
\includegraphics{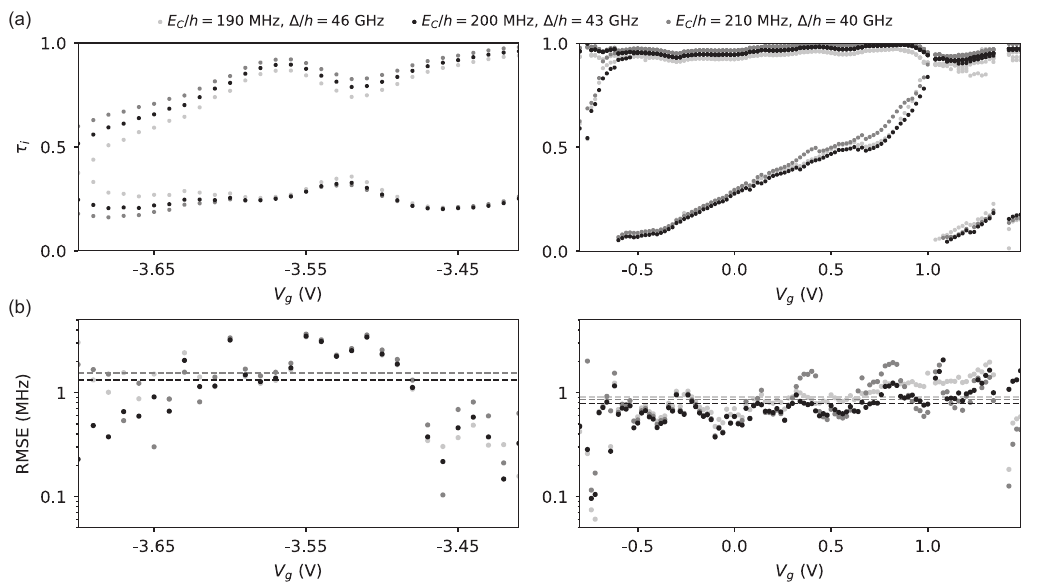}
\caption{Robustness of the extracted channel transmissions to the choice of circuit parameters. (a) Extracted transmission probabilities $\tau_i$ as a function of gate voltage for the low-frequency gate region (left) and high-frequency gate region (right). The three datasets correspond to representative compensated parameter choices, $(E_C/h,\Delta/h)=(190~\mathrm{MHz},46~\mathrm{GHz})$, $(200~\mathrm{MHz},43~\mathrm{GHz})$, and $(210~\mathrm{MHz},40~\mathrm{GHz})$. The black points indicate the nominal parameter set used in the main text. (b) Corresponding per-gate fit error, quantified by the root-mean-square error (RMSE) between the measured transition frequencies and the fitted spectrum. Horizontal dashed lines indicate the average RMSE for each parameter set over the displayed gate range. The fit includes transitions up to $f_{05}/5$. The nominal parameter set used in the main text gives the lowest mean RMSE.
}\label{fig:supp_parameter_robustness}
\end{figure*}

Figure~\ref{fig:supp_parameter_robustness} compares three compensated parameter sets,
\[
(E_C/h,\Delta/h)=(190~\mathrm{MHz},46~\mathrm{GHz}),
\quad
(200~\mathrm{MHz},43~\mathrm{GHz}),
\quad
(210~\mathrm{MHz},40~\mathrm{GHz}).
\]
For each pair, we refit the gate-dependent transmissions while keeping $E_C$ and $\Delta$ fixed. The nominal values used in the main text, $E_C/h=200~\mathrm{MHz}$ and $\Delta/h=43~\mathrm{GHz}$, are the parameter set that gives the lowest mean RMSE over the fitted gate range, as indicated by the dashed horizontal lines in Fig.~\ref{fig:supp_parameter_robustness}(b). 
The nominal superconducting gap $\Delta/h=\SI{43}{GHz}$ is comparable to values used or extracted in previous studies of semiconductor--superconductor Josephson junctions ~\cite{larsen2015semiconductor,feldstein2026controlled}.

Despite the variation of $E_C$ by about $10\%$, the extracted channel trajectories remain qualitatively unchanged. In both the low- and high-frequency gate regions, the same channel structure is recovered: one or more channels approach high transmission while additional lower-transmission channels evolve with gate voltage. The precise numerical values of individual $\tau_i$ shift slightly between parameter sets, but the inferred number of active channels and their qualitative gate evolution are robust. This shows that the physical interpretation of the data does not rely on a fine-tuned choice of $E_C$ and $\Delta$.

\section{Finite-length Josephson potential and fitting}
\label{sec:finite_length_model}

To account for finite-length effects, we use the
ballistic S--Sm--S weak-link model of
Ref.~\cite{fatemi2025nonlinearity}. The junction is
characterized by its dimensionless length
$\ell=L/\xi$, where $\xi=\hbar v_F/\Delta$,
and by the interface reflection probabilities
$R_L$ and $R_R$. We fix $R_R=0$, corresponding
to a perfectly transmitting right interface,
to avoid resonances associated with reflections
at both interfaces. The effective channel
transmission is then $\tau_{\mathrm{eff}}=1-R_L$.

With this choice, the scattering amplitude
[Eqs.~(B.11) and (B.12) of
Ref.~\cite{fatemi2025nonlinearity}] reduces to
\begin{equation}
\begin{aligned}
\Lambda(\varepsilon,\phi)
={}& \frac{1}{2}
\left[
(2\varepsilon^2-1-R_L)\cos(2\ell\varepsilon)
\right.\\
&\left.
-(1-R_L)\cos\phi
\right]\\
&-i\varepsilon\sqrt{\varepsilon^2-1}
\sin(2\ell\varepsilon),
\end{aligned}
\label{eq:finite_lambda}
\end{equation}
where $\varepsilon=E/\Delta$ is the
dimensionless energy.

The phase-dependent ground-state energy,
in units of the superconducting gap, is
obtained by integration along the imaginary
energy axis:
\begin{equation}
u_{\mathrm{FL}}(\phi)
=
\frac{1}{2\pi}
\int_{-\infty}^{\infty}d\omega\,
\operatorname{Re}
\ln\left[
\frac{\Lambda(i\omega,0)}
{\Lambda(i\omega,\phi)}
\right].
\label{eq:finite_potential}
\end{equation}
Here $\omega$ is the dimensionless imaginary-energy
integration variable, while $\ell$ is held fixed.
This expression includes contributions from both
the Andreev bound states and the continuum and
is normalized such that $u_{\mathrm{FL}}(0)=0$.

For multiple independent channels, the total
Josephson potential is
\begin{equation}
U_{\mathrm{FL}}(\phi)
=
E_{\mathrm{scale}}
\sum_i
u_{\mathrm{FL}}(\phi;R_{L,i},\ell),
\label{eq:finite_total}
\end{equation}

where $E_{\mathrm{scale}}$ is the common energy
prefactor. In the limit $\ell\to0$, this
reduces to the short-junction potential with
transmissions $\tau_i=1-R_{L,i}$.

We evaluate the potential numerically, construct
its matrix elements in the charge basis, and
diagonalize the gatemon Hamiltonian to obtain
the transition frequencies. The reflection
probabilities $R_{L,i}$ are fitted independently
at each gate voltage, while $\ell$ and
$E_{\mathrm{scale}}$ are shared across the dataset.
The charging energy is fixed at
$E_C/h=\SI{200}{MHz}$. 
The common prefactor $E_{\mathrm{scale}}$ is fitted globally, yielding
$E_{J,\mathrm{scale}}/h=\SI{47.64}{GHz}$.
In the limit $\ell\to0$, the model recovers
the short-junction phase dependence, with
the physical Beenakker potential obtained
when $E_{\mathrm{scale}}=\Delta$.

\section{Robustness of the length-dependent reconstruction}

\begin{figure*}[t!]
\centering
\includegraphics{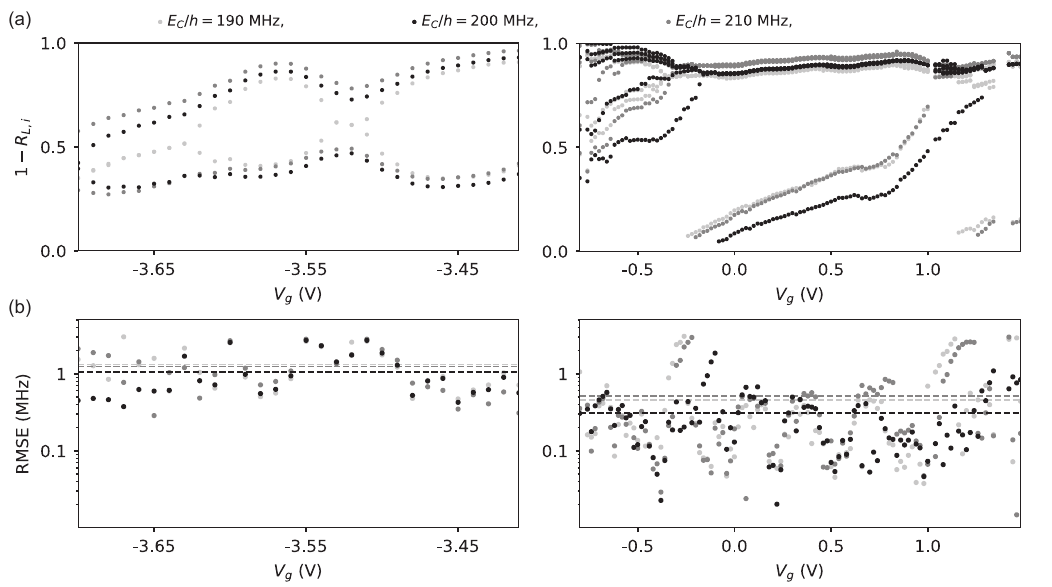}
\caption{
Robustness of the length-dependent channel reconstruction to the choice of global circuit parameters.
(a) Effective channel transmissions, $1-R_{L,i}$, extracted from the finite-length S--Sm--S model as a function of gate voltage for the low-frequency gate region (left) and high-frequency gate region (right).
The three datasets correspond to representative compensated parameter choices:
$(E_C/h,E_{J,\mathrm{scale}}/h,L/\xi)=(190~\mathrm{MHz},49.65~\mathrm{GHz},0.051)$,
$(200~\mathrm{MHz},47.64~\mathrm{GHz},0.050)$, and
$(210~\mathrm{MHz},41.11~\mathrm{GHz},0.035)$.
The black points indicate the nominal parameter set used in the main text.
(b) Corresponding per-gate fit error, quantified by the root-mean-square error (RMSE) between the measured transition frequencies and the fitted spectrum.
Horizontal dashed lines indicate the mean RMSE for each parameter set over the displayed gate range.
}\label{fig:supp_valla_robustness}
\end{figure*}

We perform the same robustness check for the length-dependent S--Sm--S model. In this model, the extracted parameters are effective interface transmissions, plotted as $1-R_{L,i}$, together with global parameters setting the circuit energy scale and the junction length. As in the short-junction analysis, these global parameters are not completely independent: changes in $E_C$, the Josephson energy scale, and $L/\xi$ can partially compensate each other in the fitted spectrum. We therefore repeat the reconstruction for three representative compensated parameter sets around the nominal solution.

Figure~\ref{fig:supp_valla_robustness} shows the resulting effective transmissions and fit residuals for
\[
(E_C/h,E_{J,\mathrm{scale}}/h,L/\xi)
=
(190~\mathrm{MHz},49.65~\mathrm{GHz},0.051),
\]
\[
(200~\mathrm{MHz},47.64~\mathrm{GHz},0.050),
\quad\mathrm{and}\quad
(210~\mathrm{MHz},41.11~\mathrm{GHz},0.035).
\]
The nominal parameter set used in the main text is the one with the lowest mean RMSE over the fitted gate range. The other two parameter choices give slightly larger residuals.

The extracted effective transmissions are qualitatively stable across these parameter choices. In the low-frequency regime, the two dominant channels show the same overall gate dependence for all three fits. In the high-frequency regime, the finite-length model also recovers the same broad channel structure: several channels remain close to high transmission, while additional lower-transmission channels evolve with gate voltage. The precise numerical values of individual $1-R_{L,i}$ shift with the chosen global parameters, especially for the lower-transmission channels, but the inferred qualitative channel evolution is unchanged. This confirms that the conclusions drawn from the length-dependent model do not rely on a fine-tuned choice of global fit parameters.

\section{Additional gatemon devices}

\begin{figure*}[t!]
\centering
\includegraphics{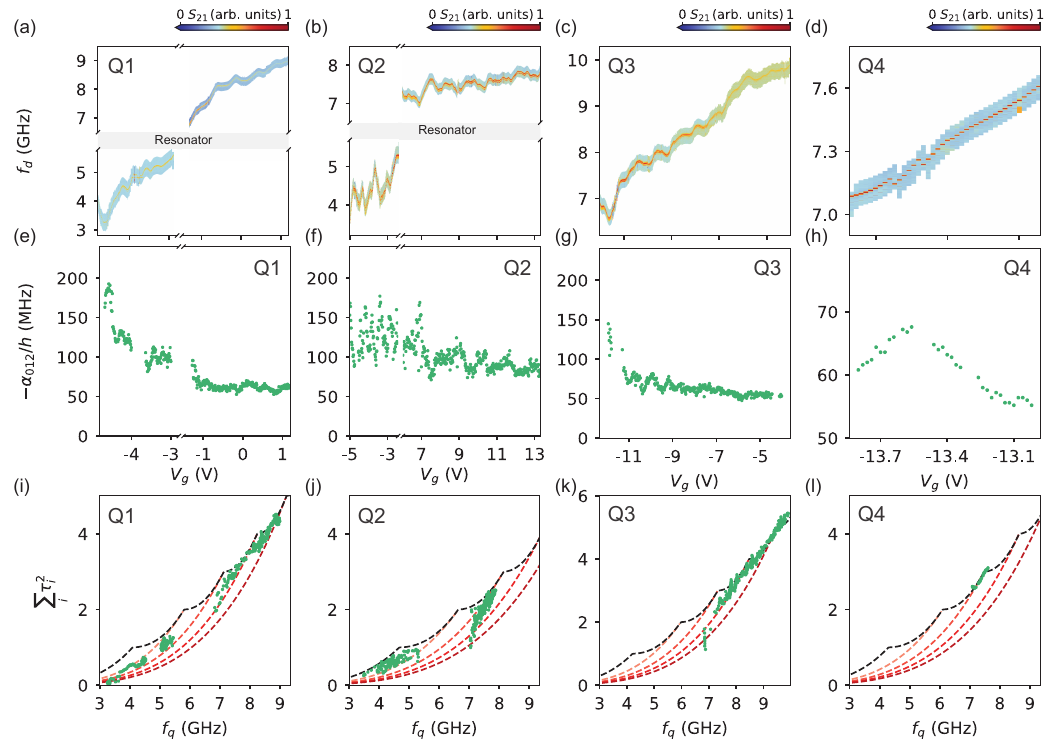}
\caption{(a--d) Gate dependence of the measured qubit transition frequency $f_q$ for devices Q1--Q4, extracted from two-tone spectroscopy. The color scale shows the normalized microwave response $S_{21}$, and the overlaid traces indicate the fitted transition frequencies. In Q1 and Q2 the axis is broken across the readout resonator frequency, indicated by the shaded resonator region. (e--h) Measured anharmonicity, $-\alpha_{012}/h$, as a function of gate voltage for the same devices. The anharmonicity varies strongly with gate voltage, reflecting changes in the junction transmission channels. (i--l) Extracted second transmission power sum, $\sum_i \tau_i^2$, plotted as a function of qubit frequency. Dashed curves indicate the expected bounds/guide curves from the short-junction model for different channel configurations. The measured points show that the devices are generally described by a small number of highly transmitting channels, with device-dependent gate evolution.
}\label{fig:more_devices}
\end{figure*}

We apply the perturbative channel-moment analysis to additional gatemon devices to estimate how the channel structure varies across junctions. Figure~\ref{fig:more_devices}(a)--(d) shows the power-averaged qubit spectroscopy as a function of gate voltage for devices Q1--Q4. In Q1 and Q2, the spectrum crosses the readout resonator frequency. This region is indicated by the shaded band and is excluded from the continuous frequency trace.

The corresponding anharmonicities, $-\alpha_{012}/h$, are shown in Fig.~\ref{fig:more_devices}(e)--(h). Using the short-junction perturbative relation between $f_q$, $\alpha_{012}$, and the second transmission power sum, we convert these measurements into estimates of $\sum_i \tau_i^2$. The resulting values are shown in Fig.~\ref{fig:more_devices}(i)--(l) as a function of qubit frequency.

The dashed red curves indicate collective-opening scenarios in which a fixed number of channels increase together with equal transmission, while the black dashed curve represents sequential opening, where one channel approaches high transmission before the next channel opens. This comparison gives a simple way to estimate both the effective number of active channels and whether they rise collectively or sequentially.

The extracted trajectories indicate that all four devices are governed by a small number of active channels, but with device-dependent opening patterns. In Q1 [Fig.~\ref{fig:more_devices}(i)], the data evolve from approximately two transmitting channels at low frequency toward four to five active channels at higher frequency, with a trajectory closer to sequential than fully collective opening. Q2 [Fig.~\ref{fig:more_devices}] shows a more collective increase at low frequency, consistent with roughly two to three channels rising together, before moving toward a higher-channel configuration at larger $f_q$. Q3 [Fig.~\ref{fig:more_devices}(k)] follows the sequential-opening guide most closely, indicating that highly transmitting channels are added one by one as the gate is tuned, reaching approximately five active channels at the highest frequencies. Q4 [Fig.~\ref{fig:more_devices}(l)] covers a narrower frequency range, but the extracted values are consistent with roughly three to four active channels and a sequential opening. Thus, while the detailed gate evolution is device dependent, the moment analysis consistently points to transport through a few relatively high-transmission channels.

\section{Fabrication and measurement setup}

The gatemon devices used in this work were previously studied in Ref.~\cite{feldstein2025gatemon}. The fabrication process and measurement setup are described in detail in that reference.

\bibliography{references}